%% file: main.tex
\documentclass[11pt,letterpaper]{article}

\usepackage[T1]{fontenc}
\usepackage[utf8]{inputenc}
\usepackage[margin=1.1in,top=1.05in,bottom=1.1in,headheight=15pt,headsep=18pt]{geometry}
\usepackage{amsmath,amsthm,amssymb,booktabs,graphicx}
\usepackage{newtxtext,newtxmath}
\usepackage{microtype,enumitem}
\usepackage{tikz}
\usepackage[font=small,labelfont=bf,margin=1em]{caption}
\usepackage{fancyhdr}
\usepackage[unicode,bookmarksnumbered,bookmarksopen,bookmarksopenlevel=1]{hyperref}
\usepackage{bookmark}
\input{common}
\hypersetup{
  pdftitle={Tight Maximin Share Guarantees for Three Agents},
  pdfauthor={Sizhe Li, Xiangtian Zhang, Kun He},
  pdfsubject={Fair allocation of indivisible goods and chores},
  pdfkeywords={maximin share, fair division, indivisible items, computer-assisted proof},
  colorlinks=true,linkcolor=nav,citecolor=sea,urlcolor=nav
}
\title{Tight Maximin Share Guarantees for Three Agents}
\author{Sizhe Li \and Xiangtian Zhang \and Kun He}
\date{}
\begin{document}
\thispagestyle{plain}
\pdfbookmark[1]{Title and abstract}{front}
\begin{center}
{\fontsize{19}{22.5}\selectfont\bfseries
 Tight Maximin Share Guarantees for Three Agents\par}
\vspace{1em}
{\large Sizhe Li\textsuperscript{1}\qquad
 Xiangtian Zhang\textsuperscript{2}\qquad Kun He\textsuperscript{2,*}\par}
\vspace{.5em}
{\small
\textsuperscript{1}School of Artificial Intelligence and Automation\\
\textsuperscript{2}School of Computer Science and Technology\\
Huazhong University of Science and Technology, Wuhan, China\par}
\vspace{.3em}
{\small\ttfamily
\href{mailto:sizheree@hust.edu.cn}{sizheree@hust.edu.cn}\quad
\href{mailto:xtzhang21@hust.edu.cn}{xtzhang21@hust.edu.cn}\quad
\href{mailto:brooklet60@hust.edu.cn}{brooklet60@hust.edu.cn}\par}
{\footnotesize\textsuperscript{*}Corresponding author\par}
\end{center}
\input{sections/abstract}
\input{sections/introduction}
\input{sections/model}
\clearpage
\input{sections/agreement}
\input{sections/pairing}
\input{sections/compatibility}
\input{sections/goods}
\input{sections/tightness}
\input{sections/algorithm}
\phantomsection
\addcontentsline{toc}{section}{Use of AI and verification}
\input{sections/ai}
\phantomsection
\addcontentsline{toc}{section}{References}
\bibliographystyle{plain}
\bibliography{refs}
\clearpage
\appendix
\input{appendix/normalization}
\input{appendix/enumeration}
\input{appendix/ordering}
\input{appendix/certificates}
\input{appendix/records}
\clearpage
\input{appendix/coverage}
\clearpage
\input{appendix/examples}
\clearpage
\input{appendix/reproduction}
\end{document}

%% file: common.tex
\definecolor{sea}{HTML}{00685E}
\definecolor{nav}{HTML}{183C5B}
\definecolor{rust}{HTML}{92451F}
\setlist{itemsep=2pt,topsep=4pt,parsep=1pt}

\newcounter{allocation}
\newtheorem{lemma}{Lemma}
\newtheorem{theorem}{Theorem}

\newcommand{\PP}{\mathcal P}
\newcommand{\LL}{\mathcal L}
\newcommand{\dd}{\setminus}
\newcommand{\ind}{\mathbf{1}}

%% file: sections/abstract.tex
\begin{abstract}
For three agents with nonnegative additive valuations, we prove that every instance of indivisible goods admits an allocation giving each agent at least $39/40$ of her maximin share (MMS). For chores, we guarantee each agent a cost of at most $44/43$ of her MMS cost. Both factors match known nine-item examples. Requiring some agent to receive exactly one bundle from her own MMS partition lowers the optimal goods guarantee to $38/39$ and leaves the chores guarantee unchanged. Transferring one cell of the common refinement of the three partitions from the owner's bundle suffices to restore $39/40$. The proof starts from a consequence of whole-bundle failure. The two other agents agree on which side to accept in every split of two residual sets per owner. A computer-assisted enumeration of pairs of owners leaves 45 records for goods and one for chores. Comparing the pairs rules out failure for chores. For goods, two averaging arguments prove both guarantees. A ten-good family shows that preserving all intersections of even a freely chosen pair of MMS partitions limits the guarantee to at most $38/39$.
\end{abstract}

%% file: sections/introduction.tex
\section{Introduction}
Suppose you divide a set of indivisible goods into three bundles and let two other agents choose before you. If the least valuable bundle is worth $\mu$ to you, you can guarantee yourself $\mu$ regardless of their choices. The largest such guarantee is your maximin share (MMS) \cite{Budish2011}. The difficulty is that the three agents may divide the goods quite differently. Each can find three satisfactory bundles, yet bundles chosen from different partitions may compete for the same item. Even with three agents, an allocation meeting all three shares need not exist \cite{KurokawaProcacciaWang2018}.

\paragraph{What failure reveals.}
Give one agent a bundle from her MMS partition and let the other two divide the remainder. The first agent meets her benchmark. Now consider a split of the remainder for which each of the others accepts at least one side. If they cannot take different sides, both must accept exactly the same side. We show that if no choice of owner and bundle works, this agreement holds on every split of two residual sets per owner.

\paragraph{Two sharp bounds.}
In the nine-good example of Feige, Sapir, and Tauber \cite{FeigeSapirTauber2021}, every allocation gives some agent at most $39/40$ of her MMS. In their nine-chore example, every allocation costs some agent at least $44/43$ of her MMS cost. We prove matching guarantees for any finite number of items. Appendix~\ref{app:examples} gives both instances and checks their bounds by enumerating all allocations.

\paragraph{Which items must stay together?}
Grouping items that belong to the same bundle in each of the three partitions gives at most 27 cells. Our allocations keep these cells intact. What if we use only two partitions?

The two-partition construction of Feige and Norkin, described by Wu, Xue, and Zhou \cite[p.~4074]{WuXueZhou2025}, treats the nine intersections of two MMS partitions as indivisible units. Even if the pair can be chosen after seeing all valuations and partitions, a ten-good family rules out guarantees above $38/39$. This bound applies only when the intersections must stay intact.

\paragraph{Our approach.}
A computer-assisted search considers two partition owners at a time. The third agent observes both owners' splits. Each owner receives a numerical label independent of the pairing. Comparing the labels settles the chores case. For goods, two records for one pair supply five sets. From these we construct two covers. One yields a whole-bundle allocation and two candidate cells for a transfer. The other shows that the owner can afford to give up one of them.

\paragraph{Why these two fractions?}
If the whole-bundle test fails at $39/40$, we find 39 sets covering 38 copies of one agent's own bundles. In normalized units the best set gives her at least $38/39$ of her benchmark. A transfer lets us use 40 sets covering 39 copies, closing the gap
\[
 \frac{39}{40}-\frac{38}{39}=\frac{1}{1560}.
\]

\subsection{Related Work}

\paragraph{Exact shares and the number of items.}
For three agents and at most eight items, an exact MMS allocation exists even when goods and chores are mixed \cite[Theorem~2]{Hsu2024}. The nine-item examples \cite{FeigeSapirTauber2021} are therefore minimal in both models. The smallest instance in which preserving a whole bundle rules out a $39/40$-MMS allocation has ten goods (Sections~\ref{sec:five} and~\ref{sec:tight}).

\paragraph{Approximation from valuations.}
For three agents with additive valuations over goods, polynomial-time algorithms achieve $7/8-\varepsilon$ \cite{AmanatidisEtAl2017} and $8/9-\varepsilon$ \cite{GourvesMonnot2019} for any fixed $\varepsilon>0$. Our algorithm takes the partitions as input. Its running time excludes the cost of finding MMS partitions.

\paragraph{Who meets the full benchmark?}
For chores, two agents can each incur at most their MMS cost while the third incurs at most $9/8$ of hers \cite{QiuEtAl2026}. With MMS partitions, we give one agent a whole bundle and cap every agent's cost at $44/43$ of her own MMS cost.

%% file: sections/model.tex
\section{Model and Main Results}
Three agents $A,B,C$ have equal entitlements. An allocation $(S_A,S_B,S_C)$ partitions a finite set $M$ of indivisible items. The bundles are disjoint, cover $M$, and may be empty. We consider goods with nonnegative additive utilities $u_i$ and, separately, chores with nonnegative additive costs $c_i$.

\subsection{From Given Partitions to MMS}
Write $\Pi_3(M)$ for the set of three-way partitions. Each agent supplies an arbitrary partition $\PP_i=(P_i^0,P_i^1,P_i^2)$. For goods, define
\[
 s_i=\min_{P\in\PP_i}u_i(P),\qquad
 \mu_i=\max_{\PP\in\Pi_3(M)}\min_{P\in\PP}u_i(P).
\]
For chores, the most costly bundle determines the benchmark,
\[
 s_i=\max_{P\in\PP_i}c_i(P),\qquad
 \mu_i=\min_{\PP\in\Pi_3(M)}\max_{P\in\PP}c_i(P).
\]
We call $\mu_i$ the MMS and any partition attaining $s_i=\mu_i$ an MMS partition.

\paragraph{Two restrictions.}
In a \textbf{whole-bundle} allocation, some agent $i$ receives exactly one $P\in\PP_i$. We may choose $i$ after seeing the instance and repartition the remainder. A \textbf{cell-preserving} allocation assigns each triple intersection $P_A^a\cap P_B^b\cap P_C^c$ intact. A coarser restriction chooses two agents and keeps every pairwise intersection of their partitions intact.

\subsection{Sharp Guarantees and a Separation}
The large enumeration enters only through the pairing lemma in Section~4. The examples in Section~7 use separate, small exhaustive checks.

\begin{theorem}[Given partitions]\label{thm:main}
For every choice of the three partitions, each of the following guarantees holds for all agents in a cell-preserving allocation.
\begin{enumerate}
\item Chores admit a whole-bundle allocation with $c_i(S_i)\le(44/43)s_i$.
\item Goods admit a whole-bundle allocation with $u_i(S_i)\ge(38/39)s_i$.
\item Goods admit an allocation with $u_i(S_i)\ge(39/40)s_i$. It either preserves a whole bundle or assigns one owner's three bundles bijectively and then transfers one cell from that owner's bundle to another agent. The cell is worth strictly less than $1/40$ of the original bundle to its owner.
\end{enumerate}
\end{theorem}

\begin{theorem}[Tightness and separation]\label{thm:tight}
For MMS partitions all three constants in Theorem~\ref{thm:main} are optimal. The optimal goods guarantee under the whole-bundle restriction remains $38/39$ if we relax it to require only that some agent receive a superset of one of her MMS bundles. For goods, preserving intersections of a freely chosen pair of MMS partitions guarantees at most $38/39$.
\end{theorem}
The examples in Theorem~\ref{thm:tight} allow the algorithm to choose among all MMS partitions. For pairwise intersections we have only an upper bound, which is strictly below the triple-cell guarantee since $38/39<39/40$.

\begin{table}[htbp]
\centering\small
\begin{tabular}{@{}lll@{}}\toprule
Setting & Result & Example \\\midrule
Goods & Optimum $39/40$ & Nine goods\\
Whole bundle, goods & Optimum $38/39$ & Ten-good family\\
Pairwise cells, goods & $\le 38/39$ & Ten-good family\\
Chores, either case & Optimum $44/43$ & Nine chores\\\bottomrule
\end{tabular}
\caption{MMS factors. Larger is better for goods and smaller for chores. The chores optimum holds with or without the whole-bundle requirement. The nine-item examples are due to Feige, Sapir, and Tauber.}
\label{tab:results}
\end{table}

\paragraph{One full benchmark.}
A whole bundle meets its owner's benchmark. In the transfer construction, the outsider whose bundle stays unchanged strictly exceeds her benchmark. Thus at least one agent meets her full benchmark in each result. The identity of this agent depends on the instance.

%% file: sections/agreement.tex
\section{What Whole-Bundle Failure Implies}\label{sec:agreement}
Index the triple intersections by $D=\{0,1,2\}^3$. We keep all 27 positions, including empty ones. Fixing one coordinate gives a \emph{face} and fixing two gives a \emph{line}. Write $X_j$ for face $j$ of owner $X$. The other two agents are its \emph{outsiders}.

\begin{lemma}[Normalization]\label{lem:normalize}
Set $d=40$ for goods and $d=43$ for chores. If a goods benchmark vanishes, a whole-bundle allocation already suffices. Otherwise we may give each agent $i$ a measure $v_i$ of mass $d$ on each of her own faces. For any union $S$ of cells,
\[
 \begin{array}{ll}
 u_i(S)\ge (s_i/40)v_i(S)&\text{for goods},\\
 c_i(S)\le (s_i/43)v_i(S)&\text{for chores}.
 \end{array}
\]
On each positive face, every cell retains its fraction of the owner's measure of the face.
\end{lemma}
\begin{proof}
On a positive own face $P$, multiply each cell's value by $40/u_i(P)\le40/s_i$ for goods or its cost by $43/c_i(P)\ge43/s_i$ for chores. Sum over the three faces. If $s_i=0$ for goods, give $i$ nothing and let the other two agents divide the items as in Appendix~\ref{app:normalization}. On a zero-cost face place auxiliary mass 43 at one position. Every subset still has original cost zero.
\end{proof}

We test whole-bundle allocations of cells at value at least 39 for goods or cost at most 44 for chores. Call a set \emph{acceptable} to $i$ if it meets the corresponding normalized target. Define
\[
 \delta_i(S)=
 \begin{cases}
 v_i(S)-40 & \text{for goods},\\
 43-v_i(S) & \text{for chores}.
 \end{cases}
\]
Then $i$ accepts $S$ exactly when $\delta_i(S)\ge-1$. Since $v_i(D)=3d$, deviations sum to zero on every three-way partition.

\begin{lemma}[Agreement]\label{lem:agreement}
Suppose the test fails. For each owner $X$, both outsiders accept the same single face. Call it the good face $X_0$ and the others bad faces $X_1,X_2$. Removing either bad face $F$ leaves a \emph{root} $R=D\dd F$. In every split of $R$ each outsider accepts exactly one side, and their choices agree.
\end{lemma}
\begin{proof}
Each outsider accepts at least one face by the zero sum. Distinct choices would leave the third face for $X$, so the acceptable faces form the same singleton for both outsiders.

Give $F$ to $X$. In any split $R=S\sqcup T$, each outsider has
\[
 \delta_i(S)+\delta_i(T)=-\delta_i(F)>1.
\]
Again each has a choice and distinct choices would succeed. The rejected side has deviation below $-1$, so the accepted side has deviation above $2$.
\end{proof}

\paragraph{Low and high sets.}
Call the side of smaller measure \emph{low} and the other \emph{high}. The two outsiders agree on these labels. For goods, low sets have value below 39 and high sets above 42. For chores, low sets cost less than 41 and high sets more than 44. The accepted side is high for goods and low for chores. Splitting a root into its two faces gives the same bounds for the good and bad faces in that root.

\paragraph{Transfer between roots.}
Any two roots share an outsider. A set contained in both has the same label in both, by the strict gaps for that outsider. Low sets are closed under taking subsets by nonnegativity. Thus deleting a bad face $F$ sends a low set $L$ to a low set $L\dd F$ in $D\dd F$. If a high set $W$ avoids $F$, it remains high there, so $D\dd(F\cup W)$ is low.

%% file: sections/pairing.tex
\section{A Finite Pairing Lemma}\label{sec:pairing}
Write $X_{0j}=X_0\cup X_j$ for $j=1,2$. To record every split of a root $R$, store its family $\LL_R$ of inclusion-maximal low sets. A set is low precisely when contained in a member of $\LL_R$. Complementation within $R$ takes the members of $\LL_R$ to the minimal high sets. For two owners $X,Y$, a \emph{record} lists these families in the order
\[
 X_{01},\quad X_{02},\quad Y_{01},\quad Y_{02}.
\]
The third agent $Z$ observes all four roots. Each owner observes the two roots of the other owner. GPT-6.3 identified this four-root search strategy within the authors' framework.

\begin{lemma}[Pairing, computer-assisted]\label{lem:pair}
If the whole-bundle test fails, every pair of owners yields, up to relabeling, one of the 45 goods records or the single chores record summarized in Appendix~\ref{app:records}.
\end{lemma}
\begin{proof}
We give the search invariant, the branching rule and the numerical test. For every actual failure, at least one branch agrees with that failure after each stage, up to relabeling. We need no converse.

\paragraph{Which labels are forced?}
In a root of $X$, the intersection with any face of $Y$ is low. Indeed, $Y$ assigns it at most $d$, but every high set has measure above $d$. Consequently any high set lying in a face of $Y$ must meet both bad faces of $X$. If it missed one, it would remain high in the root obtained by deleting that face.

\paragraph{From nine lines to 27 cells.}
Hide the faces of $Z$ and start with the nine lines $X_a\cap Y_b$ as atoms. Use the forced labels above and those of the faces in each root. For every undecided split into unions of atoms, try each side as the low side. Downward closure settles all its subsets. One choice agrees with the actual failure. Interchanging owners or their two bad faces only renames the state.

Split each line into three cells in two steps, retaining all previous decisions. Only splits separating the two new pieces can require a choice. After 18 refinements every subset is visible. Appendices~\ref{app:enumeration} and~\ref{app:ordering} justify the traversal and the ordering of each line by $Z$'s measure.

\paragraph{Restoring the third partition.}
A face of $Z$ selects one position per line. Enumerate disjoint triples of these transversals and all three choices of the good face. When equivalent positions are grouped, retain their multiplicities. The true partition occurs among these choices. Transfer the labels of Section~\ref{sec:agreement} to the two new roots wherever possible. No further branching on these roots is needed.

\paragraph{Why a numerical rejection is sound.}
Test one observer at a time. For a low set $L$ in $D\dd F$ use $v(L)<39$ for goods or $v(L\cup F)<85$ for chores. The latter follows because the high complement costs more than 44 out of 129. Suppose a nonempty list of sets with strict bounds $v(S_j)<b_j$ covers each block $Q$ of known mass in a partition at least $r_Q$ times. Counting repetitions gives
\[
 \sum_Q r_Qv(Q)\ \le\ \sum_j v(S_j)\ <\ \sum_j b_j .
\]
If the left side reaches the right side, the branch is impossible. On ordered lines one can replace the minimum multiplicity by the minimum prefix average (Appendix~\ref{app:certificates}). Floating-point computations propose weights. Each numerical rejection requires a verified integer inequality.

The enumeration stops after transfer. It leaves 45 records for goods and one for chores, possibly including unrealizable records. Appendix~\ref{app:checks} gives the intermediate counts. The proof below uses only the four family sizes in each record and five specified sets in each of two goods records.
\end{proof}

%% file: sections/compatibility.tex
\section{Which Pairs Can Coexist?}\label{sec:pairs}
Give owner $X$ the label
$k_X=\max_{j=1,2}|\LL_{X_{0j}}|$.
This label is the same in both records involving $X$, since relabeling cells and interchanging bad faces preserve it. The chores record gives only $(11,20)$. Among three owners two would have to share a label, yet no equal pair occurs. Thus chores admit a whole-bundle allocation, proving part~1 of Theorem~\ref{thm:main}.

For goods the 45 records give the following pairs, grouped by their smaller label.
\[
\begin{array}{c@{\quad}l@{\qquad}c@{\quad}l}
 \toprule
 k&\text{Larger partners}&k&\text{Larger partners}\\\midrule
 5&8,9,12 &11&18,19,20\\
 6&12     &12&13\\
 7&13     &13&16\\
 8&9,13   &14&15\\
 9&21     &15&19\\
          &&16&29\\\bottomrule
\end{array}
\]
No label is paired with itself. Write the three labels as $x<y<z$. The smallest of three labels needs two larger partners that are themselves paired. Only $5,8,11$ have two or more larger partners. Among these three lists, only the list for $5$ contains a pair from the table, namely $(8,9)$. Hence $(k_A,k_B,k_C)=(5,8,9)$ after relabeling. Only two records realize the pair $(8,9)$ in the list, rows 43 and 44 of Appendix~\ref{app:records}. We use only what these two records have in common.

%% file: sections/goods.tex
\section{Two Guarantees by Averaging}\label{sec:five}
If a whole-bundle allocation attains 39, it proves both goods guarantees. Suppose the test fails. Call a high set a \emph{winner}. Number cell $(a,b,c)$ by $9a+3b+c$. For owners $B,C$, each of the two possible records gives the five winners in Table~\ref{tab:cert} after relabeling. To see why the same sets work, take the union of the corresponding minimal winners in the two records. A superset of a winner in the same root is still high. Specifically, the five minimal winners, listed in table order, are
\[
\begin{gathered}
 \{p,11,19\},\quad \{7,11,15\},\quad \{15,19\},\\
 \{5,q,26\},\quad \{5,r,26\}.
\end{gathered}
\]
Here $(p,q,r)=(12,18,18)$ in row 43 and $(9,21,9)$ in row 44. Appendix~\ref{app:records} gives the masks and relabeling.

For each row put $L_i=D\dd(F_i\cup W_i)$. Since $W_i$ avoids $F_i$, the set $L_i$ is low for $A$. The first three faces belong to $B$, so $L_1,L_2,L_3$ are also low for $C$. For the fourth row $W_4$ avoids $A_1$. The roots $C_{02}$ and $A_{02}$ share observer $B$. By Section~\ref{sec:agreement}, $W_4$ is high in both. Hence $L_*=D\dd(A_1\cup W_4)$ is low for $C$.

\begin{table}[htbp]
\centering\small
\begin{tabular}{@{}clccc@{}}
\toprule
$i$ & $W_i$ & $F_i$ & $H$ for $A$ & $V$ for $C$\\\midrule
1 & $\{9,11,12,19\}$ & $B_2$ & $5L_1$ & $5L_1$\\
2 & $\{7,11,15\}$    & $B_1$ & $8L_2$ & $2L_2$\\
3 & $\{15,19\}$      & $B_1$ & $L_3$  & $L_3$\\
4 & $\{5,18,21,26\}$ & $C_1$ & $5L_4$ & $5L_*$\\
5 & $\{5,9,18,26\}$  & $C_1$ & $6L_5$ & ---\\\midrule
\multicolumn{3}{@{}l}{Add bad faces}
& $3B_1+3B_2$ & $7A_1+2A_2$\\
&&& $+6C_1+2C_2$ & $+3B_1+3B_2$\\\midrule
\multicolumn{3}{@{}l}{Number of terms}&39&28\\\bottomrule
\end{tabular}
\caption{Two multisets of low sets. Each coefficient counts copies. For $V$ the fourth winner uses $A_1$ in place of $C_1$.}
\label{tab:cert}
\end{table}

\paragraph{The averaging rule.}
Read sums of sets as sums of their indicators, and compare them cell by cell. Sets and faces may repeat. If $m$ sets cover $m-1$ copies of an agent's own faces, additivity and nonnegativity give a mean value of at least
\[
 \frac{40(m-1)}{m}.
\]
The two cases we need are $m=39$ and $m=40$. In the latter case the mean is at least 39. If some terms are strictly below 39, some other term must be strictly above it. Appendix~\ref{app:coverage} checks the covers by hand.

\paragraph{A whole bundle.}
The 39 terms of $H$ cover 38 face copies,
\[
 H\ \ge\ M_A:=10A_0+14A_1+14A_2.
\]
Give $A$ her most valuable term, worth at least $40\cdot38/39$. If it is $L_i$, give $F_i$ to its owner and $W_i$ to the remaining agent. If it is a bad face $X_j$, give $X_{3-j}$ to $X$ and $X_0$ to the remaining agent. In either case the owner gets 40 and the other outsider gets more than 42. Lemma~\ref{lem:normalize} proves part~2 of Theorem~\ref{thm:main}.

\paragraph{One transfer.}
Start with $(C_2,C_0,C_1)$ for $(A,B,C)$. Agent $B$ gets more than $42$, and $C$ gets $40$. Only $A$ falls short. Consider two cells of $C_1$ in the line $B_1\cap C_1$.
\[
 g_0=13=(1,1,1),\qquad g_1=22=(2,1,1).
\]
We show that either cell suffices for $A$ and that at least one is worth less than one unit to $C$.

For $A$, write each cell for its singleton. Two changes to $H$ each cover one extra face.
\begin{align*}
 H+L_4+g_0 &\ge M_A+A_1,\\
 H-L_4+L_2+L_5+g_1 &\ge M_A+A_2.
\end{align*}
In each line attach the indicated cell to one copy of $C_2$ in $H$. The subtraction in the second line removes one of five copies of $L_4$. Each line now has 40 sets covering 39 face copies. Their mean is at least $39$. The other 39 sets are low, so $v_A(C_2\cup\{g_t\})>39$ for both $t=0,1$.

For $C$, put $R_t=C_1\dd\{g_t\}$. The second cover gives
\[
 V+6R_0+6R_1\ \ge\ 10C_0+21C_1+8C_2.
\]
Again 40 sets cover 39 face copies. All 28 terms of $V$ are low, so some $R_t$ is worth strictly more than $39$ to $C$. Choose that $t$ and return
\[
 (S_A,S_B,S_C)=(C_2\cup\{g_t\},\, C_0,\, R_t).
\]
Because $v_C(C_1)=40$ and $v_C(R_t)>39$, the transfer costs $C$ strictly less than $1/40$ of her face, a fraction unchanged by normalization. Applying Lemma~\ref{lem:normalize} proves part~3.

\paragraph{Why ten goods are necessary.}
In each record the five minimal winners above use eight distinct positions outside $\{13,22\}$. None can be empty, since deleting an empty position preserves both observers' values and contradicts minimality. Both candidates have positive value to $A$ since $C_2$ alone is low. Thus whole-bundle failure at $39/40$ requires at least ten nonempty cells.

%% file: sections/tightness.tex
\section{Tight Examples and Separation}\label{sec:tight}
\begin{proof}[Proof of Theorem~\ref{thm:tight}]
The nine-item examples of Feige, Sapir, and Tauber \cite{FeigeSapirTauber2021} give the unrestricted obstructions. In the nine-good example each MMS is 40 and someone gets at most 39. In the nine-chore example each MMS is 43 and someone pays at least 44. Theorem~\ref{thm:main} matches both bounds. Appendix~\ref{app:examples} gives integer checks.

\begin{table}[htbp]
\centering\small
\begin{tabular}{@{}c*{10}{r}@{}}\toprule
 &1&2&3&4&5&6&7&8&9&10\\\midrule
$A$&25&22&19&14&11&11&8&5&1&1\\
$B$&28&24&22&13&10&9&6&4&1&0\\
$C$&28&25&21&13&9&9&7&4&1&0\\\bottomrule
\end{tabular}
\caption{Base values for ten goods. Each row sums to 117 and admits a partition into three equal bundles.}
\label{tab:ten}
\end{table}

\paragraph{Two restrictions at once.}
Under the values in Table~\ref{tab:ten}, the following bundles are each worth 39 to their owner. Thus every MMS is 39.
\[
\begin{array}{c|ccc}
 A&\{1,4\}&\{2,5,8,10\}&\{3,6,7,9\}\\
 B&\{2,6,7\}&\{1,5,9,10\}&\{3,4,8\}\\
 C&\{3,5,6\}&\{2,4,9,10\}&\{1,7,8\}
\end{array}
\]
Fix these partitions. Enumerate the inclusion-minimal sets worth at least 39 to each agent. The families have sizes $40,29,29$. Exactly 11 disjoint triples exist, each exhausting all ten goods. Every successful allocation contains such a triple, so these are all the successful allocations.

In none does anyone receive a superset of an own bundle. For $AB$ to preserve intersections, items $(5,10)$ must stay together, as must $(6,7)$. For $AC$ the pairs are $(2,10)$ and $(3,6)$. For $BC$ the pair is $(9,10)$. Each of the 11 allocations violates all three requirements (Appendix~\ref{app:examples}). By integrality, someone gets at most 38 under any of these restrictions.

\paragraph{Forcing unique MMS partitions.}
Fixing the partitions matters. In the base instance, $C$ values item 10 at zero and may move it from $\{2,4,9,10\}$ to $\{1,7,8\}$ in her partition. Then $C$ receives an entire bundle of this new MMS partition in row~1 of Table~\ref{tab:eleven}. To rule out such choices, multiply the base values by an integer $K\ge5081$. For each agent add $1,64,32,16,8,4,2$ to items 4 through 10, respectively. In each own bundle subtract the total increment from its unique item numbered 1 through 3. Each MMS remains $39K$. Every subset changes by at most 127, so value $39K$ requires zero perturbation. Distinct powers of two can cancel here only if each tail item is selected exactly when its leading item is. Each MMS partition is therefore unique up to order.

Under either restriction someone gets at most $38K+127$, strictly below $39K\cdot(39/40)$ for $K>5080$. Moreover,
\[
 \lim_{K\to\infty}\frac{38K+127}{39K}=\frac{38}{39}.
\]
Every guarantee above $38/39$ fails on a finite instance. This proves tightness for whole bundles. For pairwise intersections, the same family gives an upper bound of $38/39$ for every choice of pair, strictly below the triple-cell guarantee of $39/40$.
\end{proof}

\subsection{Tracing the Ten-Good Example}
Return to the unperturbed values and the displayed partitions. Both outsiders value each owner's bundles at $(41,38,38)$. The target $39\cdot39/40=38.025$ requires at least 39 in integer units, so the whole-bundle test fails.

Swap the bad faces of $A$ and keep the indices of $B,C$. The nonempty cells are
\[
\begin{array}{c|rrrrrrrrrr}
\text{Cell}&5&7&9&11&13&15&19&21&22&26\\ \hline
\text{Item}&1&4&6&7&9&3&2&5&10&8
\end{array}
\]
\input{figures/cells}
Figure~\ref{fig:cells} shows the three faces of $C$. Item 9 lies in $A_1,B_1,C_1$ at index $9+3+1=13$. Item 10 lies in $A_2,B_1,C_1$ at index $18+3+1=22$. Complementing minimal winners yields family sizes $(5,5),(7,8),(7,9)$ and labels $(5,8,9)$. Empty positions can all be included in maximal low sets without changing the counts.

\begin{table}[htbp]
\centering\small
\begin{tabular}{@{}cllcc@{}}\toprule
Agent & Before & After & Old & New\\\midrule
$A$ & $1,7,8$ & $1,7,8,10$ & 38 & 39\\
$B$ & $3,5,6$ & $3,5,6$ & 41 & 41\\
$C$ & $2,4,9,10$ & $2,4,9$ & 39 & 39\\\bottomrule
\end{tabular}
\caption{Transferring item 10 from $C$ to $A$ in original units. Normalization multiplies the values by $40/39$.}
\label{tab:worked}
\end{table}

Initially $A$ has 38. Each candidate is worth 1 to $A$, but transferring item 9 leaves $C$ with only 38. Item 10 costs $C$ nothing and gives Table~\ref{tab:worked}. In the notation of Section~\ref{sec:five}, $R_0$ is worth 38 and $R_1$ is worth 39 to $C$ before normalization. Thus only $R_1$ clears the threshold.

%% file: figures/cells.tex
\begin{figure}[htbp]
\centering
\begin{tikzpicture}[x=7mm,y=7mm,font=\normalsize]
\foreach \offset/\face/\holder in {0/0/B,4.65/1/C,9.3/2/A}{
  \begin{scope}[xshift=\offset*7mm]
    \node[font=\small\bfseries] at (1.5,4.27) {$C_{\face}\to \holder$};
    \foreach \k in {0,1,2}{
      \node at (\k+.5,3.45) {$A_{\k}$};
      \node at (-.55,2.5-\k) {$B_{\k}$};
    }
    \ifnum\face=1
      \fill[nav!12] (1,1) rectangle (2,2);
      \fill[sea] (2,1) rectangle (3,2);
    \fi
    \draw[step=1,black!55,thin] (0,0) grid (3,3);
  \end{scope}
}
\foreach \a/\b/\c/\itemid in {0/1/2/1,2/0/1/2,1/2/0/3,0/2/1/4,2/1/0/5,1/0/0/6,1/0/2/7,2/2/2/8,1/1/1/9,2/1/1/10}{
  \ifnum\itemid=10
    \node[white,font=\small\bfseries] at (4.65*\c+\a+.5,2.5-\b) {\itemid};
  \else
    \node at (4.65*\c+\a+.5,2.5-\b) {\itemid};
  \fi
}
\draw[nav,line width=.9pt] (5.65,1) rectangle (7.65,2);
\end{tikzpicture}
\caption{The three faces of $C$ and their initial recipients in the ten-good example. Entries are item numbers. The two outlined cells share $B_1\cap C_1$. Giving item 10 to $A$ leaves $C$ at 39, whereas giving item 9 leaves $C$ at 38.}
\label{fig:cells}
\end{figure}
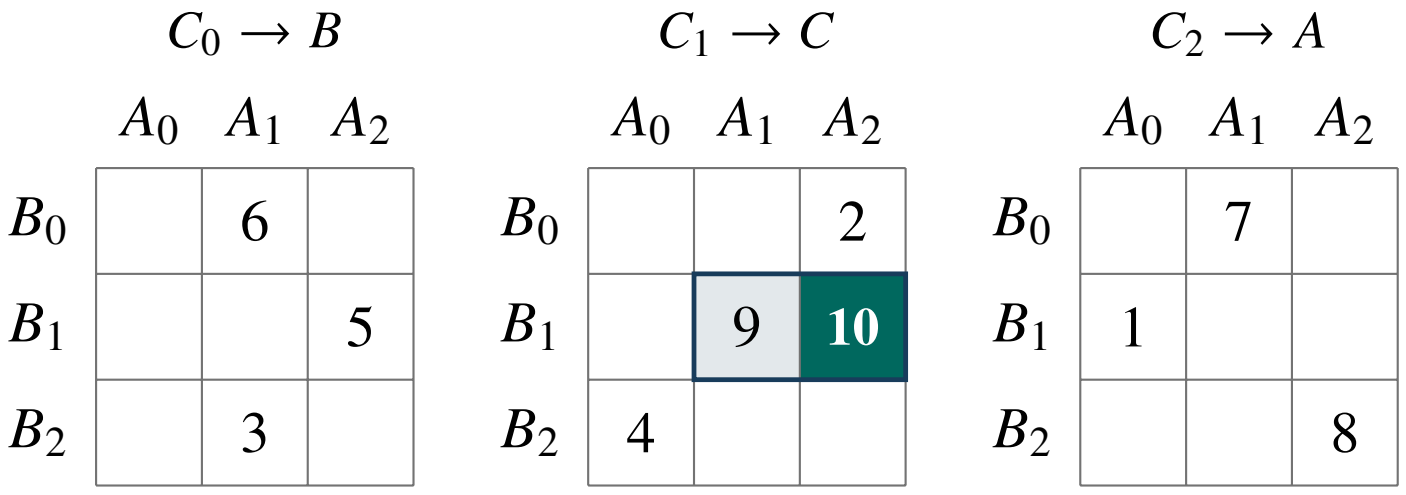

%% file: sections/algorithm.tex
\section{Algorithm and Discussion}
\subsection{Finding an Allocation Given the Partitions}
Once the partitions are given, finding an allocation requires no search over records. Algorithm~\ref{alg:alloc} sums the original measures in at most 27 cells. For each of nine owner-face choices, try subsets of the remaining 18 cells for one outsider and give the complement to the other. These trials suffice for chores and whole-bundle goods.

For unrestricted goods, if necessary, try three owners, six bijections, two recipients, and at most nine cells on the owner's assigned face. These $3\cdot6\cdot2\cdot9=324$ candidates include a solution by Theorem~\ref{thm:main}. Check the thresholds and loss fraction in original units. The algorithm uses $O(|M|)$ arithmetic operations given the partitions, excluding the cost of computing MMS partitions.

\input{figures/algorithm}

\subsection{Faster Two-Agent Splits}
After fixing a face, two faces $P,Q$ remain. Let $f,h$ be the two outsiders' additive scores (utilities for goods and negated costs for chores). They seek $S\subseteq P\cup Q$ satisfying
\[
 f(S)\ge a,\qquad h(S)\le h(P\cup Q)-b.
\]
Here $a,b$ are their respective signed targets, and the second outsider receives the complement of $S$ in $P\cup Q$. List subsets of each face with both measures, at most $2^9=512$ entries per list. Scan subsets $U$ of $P$ in increasing order of $f$. Add subsets $V$ of $Q$ in decreasing order of $f$ while $f(V)\ge a-f(U)$. The threshold only decreases. Keeping the smallest $h(V)$ seen and its witness suffices to test $h(U)+h(V)\le h(P\cup Q)-b$. Ties and negative scores pose no problem.

\subsection{Correctness and Scope}
A normalized whole-bundle solution meets the original thresholds by Lemma~\ref{lem:normalize}. Thus failure in steps 1 and 2 implies normalized failure, precisely the hypothesis of Lemma~\ref{lem:agreement}.

Steps 3 and 4 include the owner, bijection, recipient, and cell from the normalized construction. The cell's fraction of the face value is unchanged. The outsider whose bundle is unchanged receives the good face, worth more than 42 in normalized units. Thus she meets her full benchmark, and the allocation passes the threshold and loss tests. Cross multiplication handles strict comparisons exactly for rational inputs.

\paragraph{The role of the third partition.}
Items 9 and 10 share $B_1\cap C_1$ but occupy different faces of $A$. The third partition allows the transfer of item 10 alone in Table~\ref{tab:worked}. This observation rules out only one pair for that allocation. Section~\ref{sec:tight} checks all 11 allocations and forces unique partitions to rule out every choice.

The five winning sets and the ten-good family determine the exact cost of preserving a bundle. For pairwise intersections, the example proves an upper bound. Our argument does not establish whether that bound is attainable.

%% file: figures/algorithm.tex
\begin{figure}[htbp]
\centering
\begin{minipage}{.97\columnwidth}\hrule\medskip
\small
\refstepcounter{allocation}\label{alg:alloc}\textbf{Algorithm \theallocation\quad Allocation from three partitions}\\
\textbf{Input}\quad Additive measures, partitions, target guarantee.\\
\textbf{Output}\quad A complete allocation as in Theorem~\ref{thm:main}.
\begin{enumerate}
\item Compute $s_i$ and the thresholds. Form the triple intersections and sum the three measures in each cell.
\item For each owner $X$ and each own face $F$,
\begin{enumerate}
\item Give $F$ to $X$. Call the outsiders $Y,Z$.
\item Seek a split of $D\dd F$ meeting both outsiders' thresholds. Return on success.
\end{enumerate}
\item Only the $39/40$ goods case remains. Try each owner, bundle bijection, and other recipient.
\item For each choice, try moving one cell from the owner's bundle to the recipient. Return if the loss is strictly below $1/40$ of the bundle's value to its owner, everyone meets the target, and the outsider whose bundle is unchanged meets her full benchmark.
\end{enumerate}
\medskip\hrule\end{minipage}
\caption*{The algorithm uses original values and needs neither the pairing tables nor the agents' labels.}

\end{figure}

%% file: sections/ai.tex
\section*{Use of AI and verification}
The authors developed the overall framework for proving the guarantees by contradiction and classifying roots by their maximal low sets. Within this framework, GPT-6.3 discovered the four-root search argument in Section~\ref{sec:pairing}. Because one agent observes all four roots of the other two owners, the search can fully label just those four roots and test necessary conditions on the remaining two.

OpenAI Codex assisted with further derivations, search implementation, numerical checks, examples and English drafting and revision. The authors reviewed the main derivations of the earlier version. Manual review of the computations and author review of the simplified proof remain incomplete. Appendix~\ref{app:checks} describes the automated checks.

%% file: appendix/normalization.tex
\section{Boundary Cases of the Reduction}\label{app:normalization}
\subsection{Benchmarks and Original Measures}
Each agent's benchmark $s_i$ is her minimum bundle value for goods or maximum bundle cost for chores. The grid $D=\{0,1,2\}^3$ includes empty positions. A face consists of nine cells with one coordinate fixed. Every whole-bundle test here assigns cells intact and gives an owner exactly one of her own faces.

\paragraph{Zero goods benchmark.}
If $s_i=0$, give $i$ the empty set. Of the remaining agents $j,k$, give $j$ the bundle $P$ of her partition least valuable to $k$. Give $k$ both remaining bundles. Then
\[
 u_j(P)\ge s_j,\quad
 u_k(M\dd P)\ge\tfrac23u_k(M)\ge 2s_k.
\]
This cell-preserving whole-bundle allocation meets both goods guarantees. Hence every own bundle has positive value in the failure analysis.

\paragraph{Zero-cost faces.}
If $c_i(P)=0$, nonnegativity makes every subset of $P$ costless to $i$. Assign auxiliary cost 43 to any one position of that face, possibly empty, and zero to the rest. Every $S\subseteq P$ satisfies $c_i(S)=0\le s_i v_i(S)/43$. If $s_i=0$, treat all three faces this way. Discard empty positions when recovering the allocation.

\paragraph{Recovery.}
With positive denominators, decompose $S$ along $i$'s own faces. For goods,
\[
\begin{aligned}
 u_i(S)&=\sum_{P\in\PP_i}\frac{u_i(P)}{40}v_i(S\cap P)\\
 &\ge\frac{s_i}{40}v_i(S).
\end{aligned}
\]
For chores replace $u_i(P)/40$ by $c_i(P)/43$ and reverse the inequality. For a cell $g\subseteq P$ transferred by the goods owner,
\[
 \frac{u_i(g)}{u_i(P)}=\frac{v_i(g)}{40}.
\]
The strict loss bound therefore holds in original units. Positive value to the recipient ensures that the transferred cell contains an item.

\subsection{Strict Gaps and Downward Closure}
After a bad face $F$ of $X$ is removed, the outsiders accept exactly the same side of each split. For each outsider a goods root exceeds 81 and the low side is below 39, so the high side exceeds 42. A chores root costs less than 85 and its heavy side exceeds 44, so the light side costs less than 41.

The low family $\mathcal D_R$ contains the empty set, is downward closed, and contains exactly one of each pair $S,R\dd S$. Finiteness puts every low set inside a maximal one. Thus it suffices to store
\[
 \LL_R=\{L\in\mathcal D_R:\
 \nexists L'\in\mathcal D_R,\ L\subsetneq L'\}
\]
to recover all labels. Maximality refers to inclusion, independent of which low set has greatest measure.

If $L$ is maximal low, then $R\dd L$ is high. A proper high subset would have a low complement strictly containing $L$. Thus $R\dd L$ is minimal high, and the converse follows by complementation. This holds for unions of current atoms throughout the search and for all cell sets after refinement.

%% file: appendix/enumeration.tex
\section{Enumerating and Refining Four Roots}\label{app:enumeration}
\subsection{States and Invariant}
Fix owners $X,Y$ and third agent $Z$. Write
\[
 E_{ab}=X_a\cap Y_b,\qquad a,b\in\{0,1,2\}.
\]
The nine lines $E_{ab}$ start as atoms. Binary splits yield 27 singletons, with every root always a union of atoms. The program stores the maximal low families in order $X_{01},X_{02},Y_{01},Y_{02}$. Intermediate states can contain undecided splits.

Let $\mathcal A$ be the current partition into atoms. For every real failure, some retained record under an allowed relabeling has only genuinely low sets. At a completed stage it describes every $\mathcal A$-visible split exactly. We prove this invariant by stages. Appendix~\ref{app:certificates} handles the cover checks.

\paragraph{Partial information.}
Maintain the maximal known low sets $\mathcal F$ of each root. A set $S$ is known low when contained in a member of $\mathcal F$, and known high when its complement is known low. Branch if neither side is known. When inserting a low set, skip it if already covered. Otherwise remove old members it contains and insert it. This represents the updated downward closure exactly.

\subsection{Completeness on Whole Lines}
A root contains six atoms. Its bad face is low for goods and its good face is low for chores. For a root $R$ of $X$, every $Y_b\cap R$ has measure at most $d$ for $Y$, whereas high sets exceed $d$. These intersections are low. Interchanging $X,Y$ gives the remaining initial labels.

All four roots contain $E_{00}$. Orient each split by the side excluding $E_{00}$ and traverse subsets of $R\dd E_{00}$. For a current set $S$, proceed recursively. Stopping a traversal below $S$ leaves the state available for every remaining task on this and the other roots.
\begin{enumerate}
\item If $S$ is known low, every subset is low. Stop.
\item If $S$ is known high, choose a known high $W\subseteq S$, for instance the complement of a known low set. Every low subset must miss an atom of $W$. Recurse on $S\dd e$ for each atom $e$ in $W$.
\item Otherwise try marking $S$ low and marking $R\dd S$ low in separate branches. Stop in the first and apply the preceding step in the second. Use only the necessary conditions in Appendix~\ref{app:certificates} to prune at insertion.
\end{enumerate}
Forced labels agree with the true instance along its branch, and exactly one choice at an undecided split follows it. Induction gives a complete record. Exchanging owners and independently swapping each owner's bad faces gives at most eight permutations. Retaining one representative per orbit preserves every true orbit.

\subsection{Visiting Only New Splits}
Split an atom $P$ into $\{p\}$ and $Q$. Roots outside $P$ are unchanged. In roots containing $P$, the old record covers splits keeping the two pieces together. Orient every other split by the side containing $p$,
\[
 S=K\cup\{p\},\qquad K\cap P=\varnothing.
\]
Monotonicity settles the label if $K$ is high or $K\cup P$ is low. Otherwise $K$ is low and $K\cup P$ high. Extend $K$ to an old maximal low set $L$. Since $P$ was an atom, meeting it would force $L$ to contain $K\cup P$. Hence
\[
 K\subseteq L,\qquad L\cap P=\varnothing.
\]
Starting from all such $L\cup\{p\}$ covers every undecided $S$ by downward traversal. Use the same three steps while retaining $p$. If $\{p\}$ alone is known high, every set in this orientation is high. Retain the state and continue with the next root.

Order each line $e_1,e_2,e_3$ by nonincreasing $Z$-measure. Separate $e_3$ first and then $e_2$, so $v_Z(p)\le v_Z(Q)$. If $R\dd S$ is low, then
\[
 ((R\dd S)\dd Q)\cup\{p\}
\]
is also low for $Z$. As $Z$ observes all four roots, agreement forces the same label for the other outsider. The agents' original orders may differ.

\paragraph{Precluding a label change.}
If adding $p$ turns a low goods set $K$ high, then $K$ and $R\dd(K\cup\{p\})$ split $R\dd\{p\}$ into low sets. Both outsiders satisfy
\[
 v(R\dd\{p\})<78.
\]
For chores a change from below 41 to above 44 forces $v(p)>3$ and $v(D\dd\{p\})<126$. If adding the necessary bound for either observer yields an integer contradiction, every eligible old low set remains low after adding $p$. Insert these consequences together. Otherwise retain all branches.

\paragraph{Induction.}
Whole lines supply the base case. Each refinement preserves old splits and covers every new split by inclusion or recursion. Forced labels are sound and undecided splits include the true choice. After 18 refinements every subset of each root is visible.

%% file: appendix/ordering.tex
\section{Ordering and the Third Partition}\label{app:ordering}
\subsection{Justifying Ordered Measures}
Hide the partition of $Z$ and order each line independently by nonincreasing $Z$-measure. Faces of $X,Y$ are unions of lines, so this only renames cells. To use ordered numerical bounds we need witnesses for each observer that respect both order and labels.

Agent $X$ observes the two roots of $Y$ together with $Z$. If exchanging positions $p,q$ on one line changes a complete label on either root, some $T$ avoiding both has $T\cup\{p\}$ and $T\cup\{q\}$ on opposite sides of the gap. Additivity forces $X,Z$ to rank $p,q$ in the same strict order.

Sort the values of $X$ along the order fixed by $Z$ by swapping adjacent inversions. At each step a change in any complete label observed by $X$ would force $X$ and $Z$ to rank those positions in the same strict order, contradicting the inversion. This also covers ties for $Z$. Each swap therefore preserves the complete labels observed by $X$ and all of $X$'s face totals. Repeat for $Y$.

Each observer has a separate witness. Since it preserves all labels seen by that observer, it also satisfies the bounds implied by a change of label in Appendix~\ref{app:enumeration}. The sorting argument applies to the complete labels of a hypothetical failure, even when the search has exposed only some of them. Once we restore the faces of $Z$, we use the original measures and impose no ordering constraints.

\subsection{Faces as Transversals}
Each $E_{ab}$ contains one cell of each third coordinate $0,1,2$. Each face of $Z$ thus selects one position per line. Conversely, three disjoint transversals use all positions of every line and define a possible third coordinate system.

\paragraph{Single faces.}
Test each candidate $E$ against the four roots of $X$ and $Y$ observed by $Z$, using blocks $E,D\dd E$ of mass $d,2d$. Reject only on a strict contradiction. A surviving face need not extend to a feasible triple.

\paragraph{Symmetry and multiplicity.}
Merge adjacent positions on a line only after checking that their transposition preserves all four maximal low families. Such swaps generate every permutation within a class. Use one representative per class for a single face. If the second face requests a used representative, take another position in that class or reject if none remains. The last position on each line determines the third face. Map it to representatives and check membership in the retained list.

Map any real partition to these choices by independent within-class permutations on each line. Each preserves all four roots. Sort unordered triples by representative, try every good face, and identify swaps of bad faces. This retains all true triples. Recheck $Z$ with three blocks each of mass $d$.

\subsection{Transferring Constraints}
Let $F$ be a bad face of $Z$. For $X,Y$ add $v(F)<39$ for goods or $v(D\dd F)<85$ for chores. For each maximal low $L$ of the four roots, let $W=R\dd L$. Transfer two necessary labels to $D\dd F$.
\begin{enumerate}
\item $L\dd F$ is low.
\item If $W\cap F=\varnothing$, then $D\dd(F\cup W)$ is low.
\end{enumerate}
By the transfer rule in Section~\ref{sec:agreement}, each transferred label is valid. Convert it to a strict bound using the new missing face $F$. Combine with old bounds and check $X,Y$ separately. Relabel the four roots in restored coordinates and output survivors. A real failure satisfies all tests even though the two roots of $Z$ remain partially labeled.

%% file: appendix/certificates.tex
\section{Pruning Certificates and Coverage}\label{app:certificates}
\subsection{Strict Upper Bounds}
Test one observer at a time. Write $v$ for the outsider's normalized measure and $F$ for the bad face missing from $R$. A low set $L$ yields
\[
\begin{array}{l|l}
\text{Goods}&v(L)<39\\
\text{Chores}&v(L\cup F)<85.
\end{array}
\]
For chores the complement $D\dd(L\cup F)=R\dd L$ costs more than 44. This uses the missing face information lost in $v(L)<41$. Bounds 78 and 126 occur only in the respective tests for label changes. Block equalities supply lower bounds and cannot count as strict upper bounds.

\subsection{Integer Weights and Prefix Bounds}
Given $v(S_j)<b_j$, choose positive integer multiplicities $n_j$ for a nonempty selection of terms, omitting unused terms. Put
\[
 m_g=\sum_{j:g\in S_j}n_j,\qquad B=\sum_j n_jb_j.
\]
Then $\sum_g m_gv(g)<B$. With only nonnegativity and the total of a block $H$, the minimum coverage $\rho_H=\min_{g\in H}m_g$ gives a lower bound $\rho_H v(H)$.

For a union $H$ of lines with an ordered witness, write $m_1,m_2,m_3$ for the coverages on a line and $v_1\ge v_2\ge v_3\ge0$ for its values. With $v_4=0$,
\[
\begin{aligned}
 \sum_{i=1}^3m_iv_i
 &=\sum_{k=1}^3(v_k-v_{k+1})\sum_{i=1}^km_i\\
 &\ge\left(\min_{1\le k\le3}
   \frac{\sum_{i=1}^km_i}{k}\right)\sum_{i=1}^3v_i.
\end{aligned}
\]
Take $\rho_H$ as the smallest prefix average over all lines of the block. Summing over blocks gives a contradiction whenever $\sum_H\rho_H v(H)\ge B$, including equality.

\paragraph{Block choices.}
Use the three own faces for $X$ or $Y$. For $Z$ use one block of mass $3d$ before restoration, two of masses $d,2d$ for a candidate face, and three of mass $d$ for a complete partition. Always $v(H)=d|H|/9$. Drop ordering for the single-face and complete-partition tests.

\paragraph{Integer arithmetic.}
Floating-point search only suggests multipliers. The primary verifier accepts 1 to 28 terms with multiplicities at most 819200 and $b_j\le126$. Multiplying by 6 clears prefix denominators 1, 2, and 3. The right side is bounded by $6\cdot28\cdot819200\cdot126<2^{35}$ and the left by $6\cdot129\cdot28\cdot819200<2^{35}$. The verifier uses signed 64-bit integers and checks mask ranges, multiplier ranges, and block partitions.

A second verifier uses 128-bit cross products. On unordered blocks it tests concentrating all mass on each single cell. On ordered blocks it tests distributing mass uniformly on each nonempty prefix of one line. The difference decomposition above shows that the linear minimum is attained at one of these points. A missing certificate leaves the branch alive. Both checks rely on the validity of the input inequalities established in Appendices~A--C.

\subsection{The Coloring Check}
For a fixed root, use current atoms as vertices and each complement $R\dd L$ of a known maximal low set as a hyperedge. Color one side red and the other blue. The red side lies in no known low set exactly when it meets every edge. The same holds for blue. An unclassified split thus exists precisely when every edge can be made bichromatic simultaneously.

Start with no red vertices and provisionally color all remaining vertices blue. An all-red edge precludes success. For an edge without red vertices, try making each of its vertices red in turn. If neither kind of edge exists, report an unclassified split. Each step adds a red vertex, so recursion terminates and covers every possible successful extension.

After refinement a bit table checks all $2^{18}$ subsets per root. Reject records with both sides low. For remaining records report any missing label as an error. Coloring detects missing decisions, while integer covers justify pruning.

%% file: appendix/records.tex
\section{Pairing Records and Winning Sets}\label{app:records}
\subsection{From Records to Pairs}
A complete record has four integer groups. Each group starts with its number of low-set masks, followed by the masks. Encode $L$ by $\sum_{g\in L}2^g$ with $g=9x+3y+z$ and $x,y,z\in\{0,1,2\}$. Keep all 27 positions. For group lengths $a,b,c,d'$, set
\[
 k_X=\max(a,b),\qquad k_Y=\max(c,d').
\]
Table~\ref{tab:all} reports the four group lengths and the two maxima for every output record. Distinct records can have identical projections. Table~\ref{tab:decode} gives the individual masks used in the proof. Row numbers refer to this ordering of the output, so the critical records in another ordering should be identified by their contents.

\begin{table}[htbp]
\centering\small
\begin{tabular}{@{}r|rrrr|rr@{}}\toprule
Row&$X_{01}$&$X_{02}$&$Y_{01}$&$Y_{02}$&$k_X$&$k_Y$\\\midrule
1&12&7&10&13&12&13\\
2&12&7&5&5&12&5\\
3&12&7&5&5&12&5\\
4&13&6&8&4&13&8\\
5&15&8&7&19&15&19\\
6&15&9&14&4&15&14\\
7&16&6&13&9&16&13\\
8&16&6&13&9&16&13\\
9&16&5&13&6&16&13\\
10&16&5&13&6&16&13\\
11&16&6&13&9&16&13\\
12&16&6&13&9&16&13\\
13&16&5&13&6&16&13\\
14&16&5&13&6&16&13\\
15&16&5&8&13&16&13\\
16&16&6&13&9&16&13\\
17&16&6&13&9&16&13\\
18&16&6&13&9&16&13\\
19&16&6&13&9&16&13\\
20&18&5&6&11&18&11\\
21&19&5&15&9&19&15\\
22&19&5&9&11&19&11\\
23&19&5&9&11&19&11\\
\bottomrule\end{tabular}\qquad
\begin{tabular}{@{}r|rrrr|rr@{}}\toprule
Row&$X_{01}$&$X_{02}$&$Y_{01}$&$Y_{02}$&$k_X$&$k_Y$\\\midrule
24&20&5&11&9&20&11\\
25&29&5&6&16&29&16\\
26&5&4&5&12&5&12\\
27&5&5&9&7&5&9\\
28&5&5&7&12&5&12\\
29&5&11&19&15&11&19\\
30&5&5&9&7&5&9\\
31&5&7&13&10&7&13\\
32&5&7&13&10&7&13\\
33&5&5&7&12&5&12\\
34&5&5&7&8&5&8\\
35&6&5&9&12&6&12\\
36&6&5&9&12&6&12\\
37&6&5&9&12&6&12\\
38&7&7&13&10&7&13\\
39&8&7&13&10&8&13\\
40&8&7&5&5&8&5\\
41&8&4&6&13&8&13\\
42&9&5&21&7&9&21\\
\textbf{43}&9&7&8&7&9&8\\
\textbf{44}&9&7&8&7&9&8\\
45&9&5&7&21&9&21\\
\midrule Chores&11&6&6&20&11&20\\
\bottomrule\end{tabular}
\caption{Projections of all 45 goods records and the single chores record. Four family sizes precede the two owner maxima in original order. Goods rows 43 and 44 give the same pair of labels.}
\label{tab:all}
\end{table}

\paragraph{Checking final records without coloring.}
Complement each inclusion-maximal low set within its root to form the family $\mathcal W$ of minimal high sets. Check that these sets intersect pairwise, so opposite sides cannot both contain a high set. Verify that exactly $2^{17}$ subsets contain at least one $W\in\mathcal W$. Then every split has exactly one high side.

Choose a cell $p$. When excluding it, discard candidates containing it. When including it, remove $p$ from each candidate. Recurse on remaining positions and add the counts. An empty family gives zero. A family containing the empty set counts all remaining subsets. These cases partition the possibilities without duplication.

Taking the smaller of the two maxima first and dropping duplicates gives the partner lists of Section~\ref{sec:pairs}. For the pair $(8,9)$ the projections identify the two rows to inspect, but do not specify the sets in those rows.

\subsection{Decoding the Two Critical Records}
Rows 43 and 44 both have labels $(9,8)$. Set $(A,B,C)=(Z,Y,X)$ and swap the bad indices on each axis. Old coordinates $(x,y,z)$ become
\[
 (a,b,c)=(-z,-y,-x)\pmod 3.
\]
Use this map for every set in both rows. Table~\ref{tab:decode} gives the original codes. Since each low set lies inside its root, subtracting its mask from the root mask gives the winning mask without borrowing. The first entry of row 43 gives
\[
119508935-118982343=2^{19}+2^{11}+2^8.
\]
Old indices $19,11,8$ become $19,11,12$. The resulting winner lies in $B_{01}$. Its counterpart in row 44 is $\{9,11,19\}$. Their union gives $W_1$ in Table~\ref{tab:cert}. Apply the same operation to the other four entries.

\begin{table}[htbp]
\centering\small
\begin{tabular}{@{}ccrrr@{}}\toprule
$i$&Root&Root mask&Row 43&Row 44\\\midrule
1&$Y_{02}$&119508935&118982343&118982595\\
2&$Y_{01}$&16547391&14448159&14448159\\
3&$Y_{01}$&16547391&16023071&16023071\\
4&$X_{01}$&262143&221181&221055\\
5&$X_{01}$&262143&221181&221179\\\bottomrule
\end{tabular}
\caption{Low-set masks. The last two entries of row 43 use the same minimal winner.}
\label{tab:decode}
\end{table}

The five selected minimal winners in each row, allowing repetition, take the form
\[
\begin{gathered}
 \{p,11,19\},\quad \{7,11,15\},\quad \{15,19\},\\
 \{5,q,26\},\quad \{5,r,26\}.
\end{gathered}
\]
Here $(p,q,r)=(12,18,18)$ in row 43 and $(9,21,9)$ in row 44. The union in each row has eight positions and excludes 13 and 22. Removing an empty position preserves both outsiders' values, so minimal winners contain none. The recipient inequality forces positive value at 13 and 22. Thus ten nonempty cells are necessary.

%% file: appendix/coverage.tex
\section{Checking Both Covers by Hand}\label{app:coverage}
Interpret each set as its indicator on $D$, and a position as the indicator of its singleton. All inequalities are coordinatewise. Use the multiplicities in Table~\ref{tab:cert}. Put
\[
\begin{aligned}
 M_A&=10A_0+14A_1+14A_2,\\
 M_C&=10C_0+9C_1+8C_2,\qquad S=\bigcup_{i=1}^5 W_i.
\end{aligned}
\]
The ten positions of $S$ are the only ones where membership in a winner matters. Direct substitution gives the following counts.
\begin{table}[htbp]
\centering
\begin{tabular}{@{}c*{10}{r}@{}}\toprule
$g$&5&7&9&11&12&15&18&19&21&26\\\midrule
$H$&10&10&14&14&14&14&14&14&14&14\\
$V$&8&9&10&8&10&10&10&9&10&8\\\bottomrule
\end{tabular}
\caption{On $S$, the two rows equal $M_A$ and $M_C$, respectively. The set $S$ combines both possible records.}
\label{tab:counts}
\end{table}

\paragraph{Outside the ten positions.}
Off $S$, each term formed from a winner simply omits its deleted face. In particular $L_*$ omits $A_1$. Substitution gives
\[
\begin{aligned}
 H&=25D-6B_1-2B_2-5C_1+2C_2,\\
 V&=13D+2(A_1+A_2)-2B_2.
\end{aligned}
\]
Here $H\ge14$, with equality precisely on $B_1\cap C_1=\{4,13,22\}$. Thus $H\ge M_A$ everywhere. Also $V\ge11$, and $V=15$ at both candidates $g_0=13$ and $g_1=22$. Both lie in $C_1$, so
\[
 V\ge M_C+6(g_0+g_1).
\]
Adding six copies of each $R_t=C_1\dd\{g_t\}$ yields the donor inequality.

\paragraph{The two changes to the first cover.}
Off $S$, the only position where $H$ falls short of $M_A+A_{t+1}$ is $g_t$. Position 4 belongs to $A_0$, where $M_A$ needs only ten copies. On $S$ we have
\[
\begin{aligned}
 A_1\cap S&=\{9,11,12,15\}\subseteq L_4,\\
 A_2\cap S&=\{18,19,21,26\}\subseteq L_2\cup\{21\}.
\end{aligned}
\]
As indicators, $L_5-L_4=\{21\}-\{9\}$. Since $9\in L_2$, the correction $L_2+L_5-L_4$ is everywhere nonnegative and covers $A_2\cap S$. Hence
\[
\begin{aligned}
 H+L_4+g_0&\ge M_A+A_1,\\
 H-L_4+L_2+L_5+g_1&\ge M_A+A_2 .
\end{aligned}
\]
This verifies all four comparisons with just the two rows of Table~\ref{tab:counts} and the formulas off $S$.

%% file: appendix/examples.tex
\section{Obstructions and Unique Partitions}\label{app:examples}
\subsection{Two Nine-Item Examples}
We use the nine-item examples of Feige, Sapir, and Tauber \cite{FeigeSapirTauber2021}. The upper rows give goods values and the lower rows give chore costs in separate instances.
\[
\begin{array}{c|rrrrrrrrr}
 &1&2&3&4&5&6&7&8&9\\ \hline
 u_A&1&16&23&26&4&10&12&19&9\\
 u_B&1&16&22&26&4&9&13&20&9\\
 u_C&1&15&23&25&4&10&13&20&9\\ \hline
 c_A&6&15&22&26&10&7&12&19&12\\
 c_B&6&15&23&26&10&8&11&18&12\\
 c_C&6&16&22&27&10&7&11&18&12
\end{array}
\]
Place indices in a three-by-three array in row order. Agent $A$ takes rows as her partition, $B$ takes columns, and $C$ uses $\{2,4\},\{3,5,7\},\{1,6,8,9\}$. All bundles equal one third of their owner's total, giving MMS 40 for goods and 43 for chores.

For each $S_A\subseteq M$, enumerate $S_B\subseteq M\dd S_A$ and let $S_C=M\dd(S_A\cup S_B)$. Each item has three destinations, giving $3^9=19\,683$ distinct allocations. The maximum of $\min_i u_i(S_i)$ is 39, attained 63 times. The minimum of $\max_i c_i(S_i)$ is 44, attained 68 times.

\subsection{All Successful Ten-Good Allocations}
Using Table~\ref{tab:ten}, check all $2^{10}$ subsets for each agent $i$. Retain those satisfying
\[
 u_i(S)\ge39,\quad
 \forall g\in S,\ u_i(S\dd\{g\})<39.
\]
By nonnegativity these are precisely the minimal acceptable sets. The families have sizes $40,29,29$. Check $40\cdot29^2=33\,640$ ordered triples for disjointness. All 11 surviving triples exhaust the items (Table~\ref{tab:eleven}). Shrinking any successful allocation to minimal acceptable sets preserves disjointness. Since the resulting triple uses all items, nothing was removed. The list is exhaustive.

\begin{table}[htbp]
\centering\small
\begin{tabular}{@{}rll@{}}\toprule
Row & Recipients 1--5 & Recipients 6--10\\\midrule
1&\texttt{ACBCB}&\texttt{BAACA}\\
2&\texttt{BACCB}&\texttt{ACABA}\\
3&\texttt{BCAAB}&\texttt{CCABA}\\
4&\texttt{BCABA}&\texttt{CACCA}\\
5&\texttt{BCABC}&\texttt{AACCA}\\
6&\texttt{BCACA}&\texttt{BABCA}\\
7&\texttt{BCACB}&\texttt{AABCA}\\
8&\texttt{BCACB}&\texttt{AACBA}\\
9&\texttt{BCCAB}&\texttt{AAABA}\\
10&\texttt{CABCB}&\texttt{ABABA}\\
11&\texttt{CBACB}&\texttt{AABBA}\\\bottomrule
\end{tabular}
\caption{All allocations giving each agent at least 39. Concatenate the recipient strings. Row 1 is the allocation after moving item 10.}
\label{tab:eleven}
\end{table}

Write $r_j$ for the recipient of item $j$. Checking each own bundle in every row shows that none goes entirely to its owner. Preserving pairwise cells requires
\[
\begin{array}{ll}
 AB:&r_5=r_{10},\quad r_6=r_7,\\
 AC:&r_2=r_{10},\quad r_3=r_6,\\
 BC:&r_9=r_{10}.
\end{array}
\]
For every row and every pair, at least one required equality fails. The unrestricted transfer gives $A$ the set $\{1,7,8,10\}$, $B$ the set $\{3,5,6\}$, and $C$ the set $\{2,4,9\}$, meeting all targets.

\subsection{Forcing Uniqueness by Perturbation}
Fix an integer $K\ge5081$. For each agent $i$ and item $j\ge4$, write $h_i(j)$ for the unique leading item numbered 1 through 3 in its own bundle. Let
\[
 (\delta_4,\ldots,\delta_{10})=(1,64,32,16,8,4,2).
\]
After scaling values by $K$, transfer $\delta_j$ from $h_i(j)$ to $j$. Leading items have positive base values and lose at most 127, preserving nonnegativity. Each own bundle remains worth $39K$. For every subset $S$,
\[
\begin{aligned}
 u_i^K(S)&=Ku_i(S)+\Delta_i(S),\\
 \Delta_i(S)&=\sum_{j=4}^{10}\delta_j
 (\ind_{j\in S}-\ind_{h_i(j)\in S}).
\end{aligned}
\]
Since $|\Delta_i(S)|\le127<K$, equality $u_i^K(S)=39K$ forces $u_i(S)=39$ and $\Delta_i(S)=0$. Coefficients are $-1,0,1$. A leading nonzero term $\pm2^r$ dominates the remaining absolute sum of at most $2^r-1$. Thus every coefficient vanishes. The set is a union of own bundles and base value 39 forces exactly one. Every bundle of an MMS partition meets the average and hence equals it. This proves uniqueness.

For the fixed base partitions and the unique perturbed partitions, the restrictions select identical recipient strings. Under either restriction someone receives at most 38 in the base table and at most $38K+127$ after perturbation. For any $\alpha>38/39$, choose also
\[
 K>\frac{127}{39\alpha-38}.
\]
Then this agent receives strictly less than $39K\alpha$. This rules out every larger real guarantee without requiring equality at a finite instance.

\paragraph{An unrestricted allocation.}
Assign $\{3,5,7,10\}$, $\{1,4\}$, and $\{2,6,8,9\}$ to $A,B,C$, respectively. Their values are
\[
 (39K+30,\ 41K-69,\ 39K+37).
\]
All three exceed $39K$. The restrictions can therefore cause a loss even when an exact MMS allocation exists.

%% file: appendix/reproduction.tex
\section{Computational Method and Scope of Verification}\label{app:checks}
\subsection{The Finite Claim}
The computational step in Lemma~\ref{lem:pair} must cover every possible failure of the whole-bundle test. For the subsequent argument we only need the family sizes in Table~\ref{tab:all} and, for the pair $(8,9)$, the simultaneous mask inclusions in Table~\ref{tab:decode}. The projections alone do not establish the mask inclusions. We describe the enumeration here so that these claims can be checked separately from the arguments in Sections~\ref{sec:pairs} and~\ref{sec:five}.

\paragraph{Search order.}
Run the following procedure separately for goods and chores with the low-set bounds of Appendix~\ref{app:certificates}. Keep the roots in the order $X_{01},X_{02},Y_{01},Y_{02}$.
\begin{enumerate}
\item On the nine lines, initialize the low labels from Appendix~\ref{app:enumeration}. Complete the four families by branching on every undecided complementary pair. For each complete state, sort each family by increasing mask and take the lexicographically least state among its eight possible relabelings. Keep one copy of each representative.
\item Visit the lines in the order $0,1,2,3,6,4,5,7,8$, with line number $3x+y$. For each line, split off the last position in the order of Appendix~\ref{app:ordering} and then the middle position. At each step rebuild the observer bounds, and extend the affected roots by the traversal in Appendix~\ref{app:enumeration}. After each stage check for unclassified splits using Appendix~\ref{app:certificates}.
\item Recheck all four families after the last split. For every root, tabulate the downward closure on all $2^{18}$ subsets and check that each complementary pair has exactly one low side. Discard states with two low sides. An undecided pair in a surviving state indicates an incomplete traversal.
\item For each remaining state, enumerate the possible single faces of $Z$ and their disjoint triples as in Appendix~\ref{app:ordering}. Sort the three representative masks in nondecreasing order, retaining multiplicities. Test each of the three choices of good face and transfer the constraints from all four roots. Stop here, without further branching on the two roots of $Z$.
\item Give the good face coordinate 0 and the next two faces in cyclic order coordinates 1 and 2. Convert all four families to these coordinates. Preserve duplicate outputs and compute each pair of labels. For the pair $(8,9)$, decode the masks by the map in Appendix~\ref{app:records}.
\end{enumerate}

\begin{table}[htbp]
\centering\small
\begin{tabular}{@{}lrr@{}}\toprule
Stage & Goods & Chores\\\midrule
Labeled line records&1\,652&1\,752\\
Orbit representatives&215&226\\
Refinement 3&495&391\\
Refinement 6&1\,026&880\\
Refinement 9&2\,584&2\,184\\
Refinement 12&7\,258&6\,291\\
Refinement 15&27\,732&20\,457\\
Refinement 18&34\,828&35\,350\\
After recheck&34\,799&33\,183\\
Candidate faces&9\,698\,488&16\,418\,960\\
Retained faces&198\,704&290\,327\\
Candidate triples&8\,377&6\,556\\
Retained triples&3\,536&1\,925\\
Good-face choices&10\,608&5\,775\\
After transfer&45&1\\\bottomrule
\end{tabular}
\caption{Counts in the four-root search. Refinements branch on undecided labels. Face and triple counts sum over all surviving states.}
\label{tab:rebuild}
\end{table}

\subsection{Reconstructing the Numerical Tests}
\paragraph{Numerical decisions.}
One way to implement the pruning test is to introduce nonnegative variables $v_g$ for one observer at a time. For each known block $H$ impose $\sum_{g\in H}v_g=d|H|/9$. Include the line order only at stages justified by Appendix~\ref{app:ordering}. For each strict bound $(S_j,b_j)$ from Appendix~\ref{app:certificates}, impose
\[
 \sum_{g\in S_j}v_g+\varepsilon\le b_j,\qquad 0\le\varepsilon\le 1.
\]
A positive common slack exists precisely when all the strict bounds can hold, since their number is finite. This gives an alternative test using exact rational linear programming. For a proposed label change, include its necessary bound only in the test of that change.

In the reported computation, floating-point linear programs propose multipliers for the integer test of Appendix~\ref{app:certificates}. When order constraints apply, we express a decreasing line by its three nonnegative prefix weights $k(v_k-v_{k+1})$. The objective is to maximize the minimum scaled mass $9v(H)/|H|$ over the blocks, or the total mass when only the latter is known. To recover integer weights from the dual, try denominators from 1 through 4096 and round the scaled positive multipliers. A branch is pruned numerically only when the resulting integer inequality is verified. A second arithmetic check evaluates it on all the block extremes described in Appendix~\ref{app:certificates}.

\paragraph{Interpreting the counts.}
Table~\ref{tab:rebuild} gives intermediate checks for our implementation. Different choices of symmetry representatives or different success rates in finding certificates can change the intermediate counts. A stronger sound test can eliminate additional candidates. For the proof it suffices that the surviving records meet the label and winning-set conditions used in Sections~\ref{sec:pairs} and~\ref{sec:five}, after the allowed relabelings. No inference uses feasibility of a retained record.

\paragraph{Checks on the output.}
We rebuilt both searches from the nine lines and compared the complete integer records against those of an earlier run, including all multiplicities. We also checked complementary coverage of the final records by the counting recurrence in Appendix~\ref{app:records}, checked that only $(5,8,9)$ fits all three pairs for goods and that no triple works for chores, and decoded the two relevant records. For the averaging step we checked $H$, both modifications of $H$, and the donor cover from $V$ on all 27 cells, including the ten positions in Appendix~\ref{app:coverage}. For the examples, direct enumeration gives the two nine-item bottlenecks and the eleven successful ten-item assignments in Appendix~\ref{app:examples}.

\paragraph{Scope.}
We ran the main enumeration using C++17 on an arm64 machine with Apple Clang~21 and four workers per model. This version includes the projections and selected masks used in the argument. The search programs and complete record files are not distributed with this version. Reconstructing the search independently requires implementing the enumeration. Checking the final rows alone cannot establish that the search reached every relevant branch.